\documentclass[a4paper,11pt]{article}
\usepackage{pos}
\usepackage{subcaption}
\usepackage{tikz}
\usepackage[safe]{tipa}
\DeclareRobustCommand{\uprightint}{\ifnum\value{page}=1 {\usefont{T3}{cmss}{bx}{n}\char"53}\kern0.06em\fi}
\makeatletter
\newcommand\compactspaces{%
  \renewcommand\section{\@startsection{section}{1}{\z@}{2.7ex \@plus 0.5ex \@minus 0.3ex}{1.4ex \@plus 0.2ex}{\normalfont\large\secstyle}}%
  \renewcommand\paragraph{\@startsection{paragraph}{4}{\z@}{1.45ex \@plus 0.5ex \@minus 0.2ex}{-1em}{\normalfont\normalsize\bfseries}}%
  \setlength{\intextsep}{6pt plus 2pt minus 2pt}\captionsetup{skip=3pt}}
\makeatother
\definecolor{colTau1}{RGB}{196,60,60}
\definecolor{colTau2}{RGB}{220,140,100}

\AtBeginDocument{\abovedisplayskip=5pt plus 2pt minus 2pt \belowdisplayskip=5pt plus 2pt minus 2pt
  \abovedisplayshortskip=3pt plus 2pt \belowdisplayshortskip=5pt plus 2pt minus 2pt}
\newlength{\dphiunit}

\title{Initial state and early-time dynamics}

\author*[a,b,c]{\texorpdfstring{\uprightint}{}Dana Avramescu}

\affiliation[a]{CPHT, \'Ecole polytechnique, Institut Polytechnique de Paris,
  91120 Palaiseau, France}

\affiliation[b]{Department of Physics, P.O. Box 35, FI-40014 University of Jyv\"askyl\"a,
  Finland}

\affiliation[c]{Helsinki Institute of Physics, P.O. Box 64, FI-00014 University of Helsinki,
  Finland}

\emailAdd{dana.avramescu@polytechnique.edu}

\abstract{The pre-equilibrium stages of heavy-ion collisions may leave a significant imprint on the dynamics
of hard probes. These proceedings review recent studies of jets and heavy quarks in the glasma
and in kinetic theory, the two descriptions of the pre-equilibrium medium. Emphasis
is placed on the phenomenology of these probes, from heavy-quark observables to
jets in the pre-hydrodynamic phase. Coupling the heavy-quark transport to all the stages of the
collision will quantify the imprint of pre-equilibrium on observables. Recent developments toward
calculating the medium-induced radiation of jets at early times are also discussed. Such
calculations open the way to estimating the contribution of the early stages to jet quenching.}

\FullConference{
13th International Conference on Hard and Electromagnetic Probes of High-Energy Nuclear Collisions (HardProbes2026)\\
21-26 June 2026\\
Nashville, Tennessee, USA
}

\begin{document}
\maketitle
\raggedbottom
\setlength{\parindent}{0pt}

\section{Introduction}

\begin{figure}[!h]
  \centering
  \begin{tikzpicture}[x=0.0025209\textwidth, y=0.0025209\textwidth, >=latex, font=\footnotesize,
      stage/.style={right, inner xsep=3pt, inner ysep=0pt, text height=1.5ex, text depth=0.25ex}]
    \useasboundingbox (-106,-21) rectangle (238,108);
    \begin{scope}[even odd rule]
      \clip (-106.3,-36.8) rectangle (106,119) (0,0) -- (-80.2,80.2) -- (80.2,80.2) -- cycle;
      \node[anchor=south west, inner sep=0pt, outer sep=0pt] at (-106.316,-36.824) {\includegraphics[width=0.81558\textwidth]{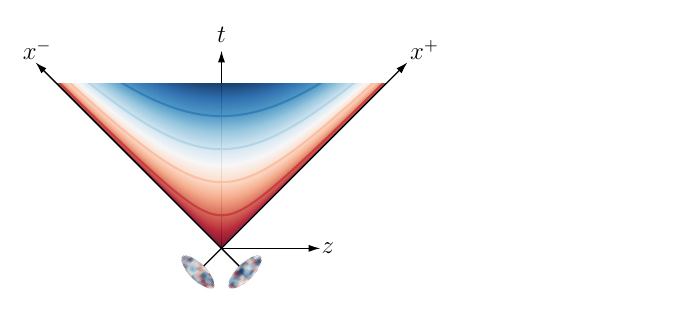}};
    \end{scope}
    \begin{scope}
      \clip (0,0) -- (-80.2,80.2) -- plot[domain=-2.275:2.275, samples=101, variable=\u] ({32.25*\u},{32.25*sqrt(1+\u*\u)}) -- (80.2,80.2) -- cycle;
      \begin{scope}[transparency group, opacity=1]
        \node[anchor=south west, inner sep=0pt, outer sep=0pt] at (-106.316,-36.824) {\includegraphics[width=0.81558\textwidth]{figures/collision_stages.pdf}};
      \end{scope}
    \end{scope}
    \draw[line width=0.65pt] (0,32.25) -- (0,79.8);
    \begin{scope}
      \clip plot[domain=-2.275:2.275, samples=101, variable=\u] ({32.25*\u},{32.25*sqrt(1+\u*\u)}) -- cycle;
      \begin{scope}[transparency group, opacity=0.17]
        \node[anchor=south west, inner sep=0pt, outer sep=0pt] at (-106.316,-36.824) {\includegraphics[width=0.81558\textwidth]{figures/collision_stages.pdf}};
        \begin{scope}[blend mode=saturation]
          \fill[gray] (0,0) -- (-79.9,79.37) -- (-79.9,79.6) -- (79.9,79.6) -- (79.9,79.37) -- cycle;
        \end{scope}
      \end{scope}
    \end{scope}
    \begin{scope}
      \clip (0,0) -- (-79.37,79.37) -- (79.37,79.37) -- cycle;
      \draw[gray!70, line width=0.8pt, opacity=0.27] plot[domain=-1.4:1.4, samples=81, variable=\u] ({47.63*\u},{47.63*sqrt(1+\u*\u)});
      \draw[gray!70, line width=0.8pt, opacity=0.27] plot[domain=-0.8:0.8, samples=81, variable=\u] ({63.50*\u},{63.50*sqrt(1+\u*\u)});
    \end{scope}
    \draw[<-, gray] (2.1,71.43) -- (91,71.43) node[stage, font=\footnotesize\itshape] {Free streaming};
    \draw[<-, gray] (2.1,55.56) -- (91,55.56) node[stage, font=\footnotesize\itshape] {Hadronization};
    \draw[<-, gray] (2.1,39.69) -- (91,39.69) node[stage, font=\footnotesize\itshape] {Quark-Gluon Plasma (QGP)};
    \draw[<-, line width=0.9pt, colTau2] (2.1,23.81) -- (91,23.81) node[stage, font=\footnotesize\bfseries] {Effective Kinetic Theory (EKT)};
    \draw[<-, line width=0.9pt, colTau1] (2.1,7.94) -- (91,7.94) node[stage, font=\footnotesize\bfseries] {Glasma};
    \draw[<-, line width=0.9pt, black] (18,-11.34) -- (91,-11.34) node[stage, font=\footnotesize\bfseries] {Color Glass Condensate (CGC)};
  \end{tikzpicture}
  \caption{Evolution of a heavy-ion collision at weak coupling, highlighting the early stages.}
  \label{fig:stages}
\end{figure}

Hard probes are produced at the very start of a heavy-ion collision, before the \textit{Quark-Gluon Plasma}
(QGP) forms. One of the big questions in the field is how the QGP is produced and
hydrodynamizes~\cite{Busza:2018rrf}. A more specific question is how the pre-hydrodynamic medium influences
hard probes, and whether its fingerprints can be found in the data. This motivates the two questions addressed
in these proceedings: \textit{Are hard probes sensitive to the early stages?} and \textit{How can this
sensitivity be quantified theoretically?}

\paragraph{Stages of a heavy-ion collision.}
The two nuclei approach each other along the light-cone directions $x^\pm = (t \pm z)/\sqrt{2}$, where $z$ is
the beam axis, and collide at the origin. The system then evolves in proper time $\tau = \sqrt{2x^+ x^-}$ and
space-time rapidity $\eta = \ln (x^+/x^-)/2$, passing through a sequence of
stages~\cite{Gale:2013da,Busza:2018rrf,Gelis:2021zmx}. Fig.~\ref{fig:stages} shows these stages at weak
coupling, each with its own theoretical description. The incoming nuclei are described by the \textit{Color
Glass Condensate} (CGC), an effective field theory for QCD at small momentum fraction $x$, where the gluon
occupation number is large, $f_g \gg 1$, and the \textit{saturation scale} $Q_s$ controls the
dynamics~\cite{Gelis:2010nm,Garcia-Montero:2025hys}. In central collisions at the LHC, typically $Q_s \approx
2\,\mathrm{GeV}$ and thus $1/Q_s \approx 0.1\,\mathrm{fm}$. The collision of the CGC fields produces the
\textit{glasma}, which consists of classical Yang-Mills fields $A^\mu$ far from
equilibrium~\cite{Lappi:2006fp}. \textit{Effective Kinetic Theory} (EKT) then takes over, as quarks and gluons
with distributions $f_{q,g}$ thermalize via the Boltzmann equation~\cite{Arnold:2002zm,Kurkela:2018wud}. Hard
probes are formed during these early stages, yet the effect of the pre-equilibrium media on them has largely
been neglected. In the following, the transport of hard probes in the glasma is discussed first, followed by
its effect on observables, the medium-induced radiation in the glasma and, lastly, the transport and radiation
of hard probes in EKT.

\section{Initial-state models}
Initial-state models describe the nucleus across different momentum fractions and resolutions, from the
valence quarks all the way to the dense gluon regime at small $x$, where the occupation saturates. They span
the CGC regime~\cite{Schenke:2012wb,Garcia-Montero:2023gex}, collinear perturbative QCD~\cite{Eskola:1999fc},
phenomenological parametrizations~\cite{Moreland:2014oya} and event
generators~\cite{Pierog:2013ria,Bierlich:2018xfw}. Most of them are well established for the bulk dynamics.
Pre-equilibrium effects on hard probes are discussed here starting from the CGC.

\paragraph{Color Glass Condensate.}
The CGC separates the fast partons, which act as static color sources, from the small-$x$ gluons, which are
described by classical fields $A^\mu$. The gluon distribution rises steeply at small $x$ and saturates at
$Q_s$~\cite{Gelis:2010nm,McLerran:1993ni}. The fields obey the Yang-Mills equations $[D_\mu, F^{\mu\nu}] =
J^\nu$, where $J^\nu$ is the color current of the sources, $D_\mu = \partial_\mu - \mathrm{i} g A_\mu$ is the
covariant derivative, $F_{\mu\nu} = \partial_\mu A_\nu - \partial_\nu A_\mu - \mathrm{i} g [A_\mu, A_\nu]$ is
the field strength and $g$ is the coupling. Nucleus 1 moves along $x^+$ and nucleus 2 along $x^-$, with color
charge densities $\rho^a_{1,2}$ and color index $a$. In the \textit{McLerran-Venugopalan} (MV)
model~\cite{McLerran:1993ni,McLerran:1993ka}, these are Gaussian variables with zero mean,
\begin{equation}
  J^{\pm,a}_{1,2} = \delta(x^\mp)\,\rho^a_{1,2}(\boldsymbol{x}_\perp), \quad
  \langle \rho^a_n(\boldsymbol{x}_\perp)\,\rho^b_n(\boldsymbol{y}_\perp)\rangle = g^2\mu^2\,\delta^{ab}\,\delta^{(2)}(\boldsymbol{x}_\perp-\boldsymbol{y}_\perp) ,
  \label{eq:mv}
\end{equation}
where $n=1,2$ labels the nucleus, $\boldsymbol{x}_\perp$ and $\boldsymbol{y}_\perp$ are positions in the
transverse plane, and $g^2\mu \propto Q_s$ sets the charge density~\cite{Lappi:2007ku}.

\paragraph{Glasma fields.}
After the two nuclei pass through each other, their CGC fields set the initial condition for the
boost-invariant glasma at $\tau=0$, namely $A^i = \alpha_1^i + \alpha_2^i$ and $A^\eta =
\mathrm{i}g\,[\alpha_1^i,\alpha_2^i]/2$, where $\alpha_{1,2}^i$ are the transverse pure-gauge fields of each
nucleus~\cite{Kovner:1995ja,Kovner:1995ts}. The fields then evolve according to $[D_\mu, F^{\mu\nu}] = 0$,
which is solved numerically~\cite{Krasnitz:1998ns}. Extensions to the (3+1)D glasma include the rapidity
dependence from small-$x$ evolution~\cite{Schenke:2016ksl} or the finite longitudinal extent of the
nuclei~\cite{Ipp:2017lho,Schlichting:2020wrv,Ipp:2024ykh}. Right after the collision, the glasma consists of
\textit{flux tubes} of longitudinal color-electric and color-magnetic fields, $E_z$ and $B_z$, coherent over
transverse domains of size $1/Q_s$~\cite{Lappi:2006fp,Dumitru:2008wn,Fukushima:2011nq}. It is also strongly
anisotropic, with very different transverse and longitudinal directions. A probe thus sees structured,
correlated and anisotropic fields. Small fluctuations around the boost-invariant fields grow as
$\exp(\lambda\sqrt{g^2\mu\tau})$~\cite{Romatschke:2005pm,Romatschke:2006nk}. The growth rate $\lambda$ may be
interpreted as a Lyapunov exponent~\cite{Pooja:2026hjg}, which connects these instabilities to chaoticity,
entropy production and the thermalization time scale~\cite{Kunihiro:2010tg,Iida:2013qwa,Werthmann:2026zso}.

\section{Transport of hard probes in the glasma}

\paragraph{Particles in glasma fields.}
The simplest probe is a colored test particle with position $x^\mu$, momentum $p^\mu$, color charge $Q^a$ and
mass $m$, which follows \textit{Wong's equations}~\cite{Wong:1970fu,Avramescu:2023qvv},
\begin{equation}
  \frac{\mathrm{d} x^\mu}{\mathrm{d}\tau} = \frac{p^\mu}{p^\tau}, \qquad
  \frac{\mathrm{d} p^\mu}{\mathrm{d}\tau} = \frac{g}{p^\tau}\, Q^a F^{\mu\nu,a} p_\nu, \qquad
  \frac{\mathrm{d} Q^a}{\mathrm{d}\tau} = -\frac{g}{p^\tau}\, f^{abc} Q^c A^b_\mu\, p^\mu ,
  \label{eq:wong}
\end{equation}
where $\mu$ labels the Cartesian components, $p^\tau$ is the $\tau$ component of the momentum in Milne
coordinates and $f^{abc}$ are the structure constants of the gauge group. The particle is deflected by the
color Lorentz force, while its color charge rotates in the background field. Many such test particles are
evolved to study how their momenta spread in the glasma, which is equivalent to solving the
\textit{Boltzmann-Vlasov} equations without collision terms~\cite{Dumitru:2006pz,Mrowczynski:2016etf}. The
particles and the fields may also be evolved together, by including the color current of the particles in the
Yang-Mills equations. Both jets and heavy quarks, the latter produced at the formation time
$\tau_\mathrm{form} = 1/(2m)$, can be followed along their full trajectories. In simpler limits, jets are
taken as eikonal, moving along the transverse coordinate $x$, and heavy quarks as static.

\pagebreak
\paragraph{Transport coefficients in the glasma.}
A probe traversing the glasma accumulates momentum kicks. The rate of its momentum broadening $\delta
p_i^2(\tau) = p_i^2(\tau) - p_i^2(\tau_\mathrm{form})$ along the direction $i$, averaged over glasma events
and color charges, defines the \textit{transport coefficients}~\cite{Ipp:2020nfu}
\begin{equation}
  \frac{\mathrm{d}}{\mathrm{d}\tau}\langle \delta p_i^2(\tau)\rangle =
  \begin{cases} \kappa_i & \text{heavy quarks}, \\ \hat{q}_i & \text{jets}. \end{cases}
  \label{eq:transport}
\end{equation}
For heavy quarks, $i=L,T$ are the directions longitudinal and transverse to the beam axis, where $T$ sums both
transverse components, and $\kappa=\kappa_L+\kappa_T$. For jets, $i=y,z$ are the directions perpendicular to
the jet axis and $\hat{q}=\hat{q}_y+\hat{q}_z$. In the QGP, $\kappa$ describes diffusion and $\hat{q}$
independent scatterings, while in the glasma both arise from coherent fields that decay in time. They may be
extracted with several methods, such as force correlators, classical transport or quantum evolution, all
yielding consistent results.

\begin{figure}[t]
  \centering
  \hspace*{\fill}\subcaptionbox{Transport coefficient of jet quarks\label{fig:transport_glasma_a}}{\includegraphics[viewport=225 5 562 295, clip, height=0.4\textwidth]{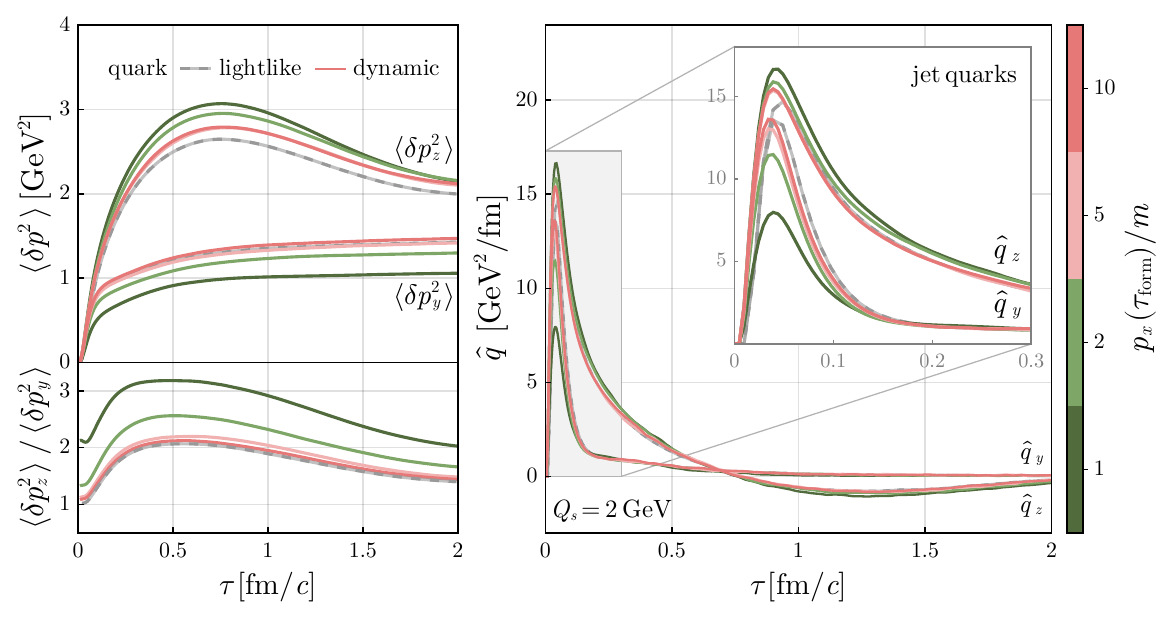}}\hspace{\fill}
  \subcaptionbox{Transport coefficient of beauty quarks\label{fig:transport_glasma_b}}{\includegraphics[viewport=225 5 562 295, clip, height=0.4\textwidth]{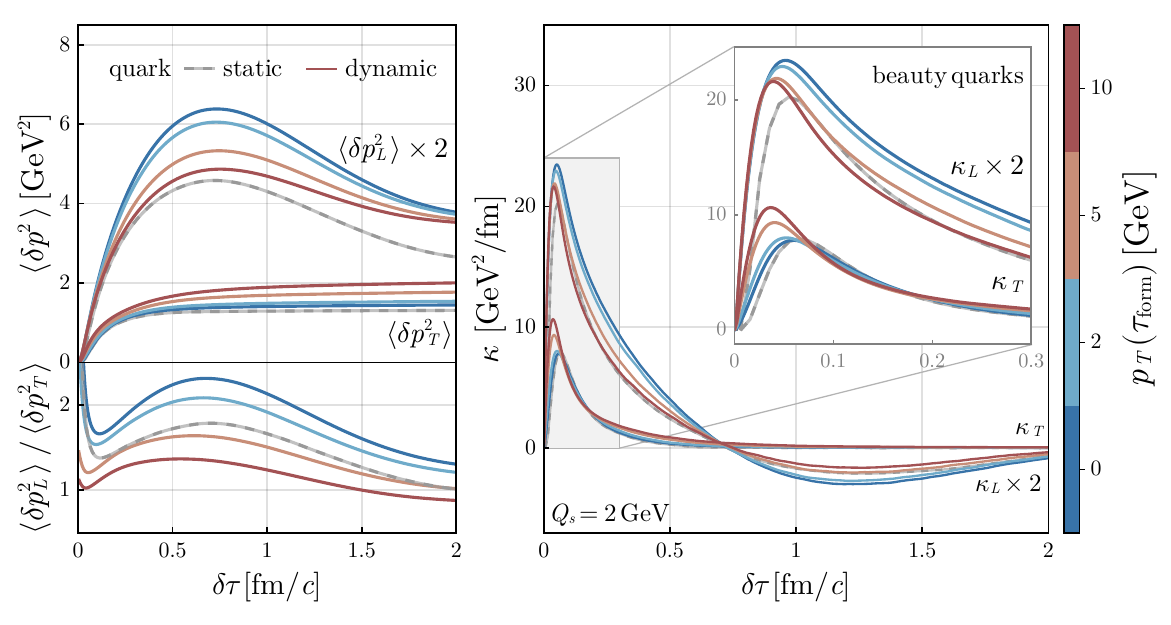}}\hspace*{\fill}
  \caption{Transport coefficients of hard probes in the glasma, from Wong's equations and force correlators.}
  \label{fig:transport_glasma}
\end{figure}

\paragraph{Force correlators.}
The momentum broadening can be expressed in terms of the correlator of the color Lorentz force $\mathcal{F}_i$
along the trajectory of the probe, as~\cite{Ipp:2020mjc,Avramescu:2023qvv}
\begin{equation}
  \langle \delta p_i^2(\tau)\rangle = g^2 \int_{\tau_\mathrm{form}}^{\tau}\!\mathrm{d}\tau'
  \int_{\tau_\mathrm{form}}^{\tau}\!\mathrm{d}\tau''\,
  \big\langle \mathrm{Tr}\big[\widetilde{\mathcal{F}}_i(\tau')\widetilde{\mathcal{F}}_i(\tau'')\big]\big\rangle .
  \label{eq:force}
\end{equation}
Here $\mathcal{F}_i = F_{i\mu}\,p^\mu/E_p$, where $E_p$ is the energy of the particle, and
$\widetilde{\mathcal{F}}_i = \mathcal{U}^\dagger \mathcal{F}_i\,\mathcal{U}$ is the force parallel transported
with the Wilson line $\mathcal{U}$ along the trajectory. The force simplifies in two limits. For a very heavy
probe, $m\to\infty$, it reduces to the electric field, $\mathcal{F}_i \to E_i$, while for a very fast probe,
$p^x\to\infty$, it becomes $\mathcal{F}_y = E_y - B_z$ and $\mathcal{F}_z = E_z + B_y$. This method is useful
since, in these kinematic limits, the broadening follows from the glasma fields alone, without evolving the
probe.

\paragraph{Jets in the glasma.}
Results for the transport coefficient $\hat{q}$ of jets are shown in Fig.~\ref{fig:transport_glasma_a}. This
coefficient was first computed for eikonal jets, using force correlators of numerical glasma
fields~\cite{Ipp:2020mjc,Ipp:2020nfu}, then with a Fokker-Planck equation and analytical fields expanded at
small $\tau$~\cite{Carrington:2021dvw,Carrington:2022bnv,Carrington:2026qlg}, and later for jets with finite
mass and energy, using Wong's equations~\cite{Avramescu:2023qvv}. The resulting $\hat{q}$ reaches very large
values at the earliest times and then falls rapidly, with a peak that grows with the saturation
scale~\cite{Ipp:2020nfu}. The broadening is larger along the beam direction, $\hat{q}_z>\hat{q}_y$, since
longitudinal electric fields kick the jet more efficiently than magnetic ones and the correlator of $E_z$
dominates over that of $B_z$ at early times~\cite{Ipp:2020mjc}. The peak in Fig.~\ref{fig:transport_glasma_a},
$\hat{q}_\mathrm{glasma} \approx 25\,\mathrm{GeV^2/fm}$ when summed over components, is roughly an order of
magnitude above the QGP value, $\hat{q}_\mathrm{QGP} \approx
2\,\mathrm{GeV^2/fm}$~\cite{JET:2013cls,JETSCAPE:2021ehl,Apolinario:2022vzg}. The ratio
$\hat{q}_\mathrm{glasma}/\hat{q}_\mathrm{QGP}$ decreases from about 12 at the peak to about 6 at $\tau\approx
1/Q_s$. Although short-lived, the glasma thus yields nearly as much broadening as the entire plasma stage,
with an estimated ratio of $\Delta p_T^2|_\mathrm{glasma} / \Delta p_T^2|_\mathrm{QGP} \approx 0.93$ from the
proper-time expansion of the glasma fields~\cite{Carrington:2021dvw}.

\paragraph{Heavy quarks in the glasma.}
Results for the transport coefficient $\kappa$ of beauty quarks are shown in
Fig.~\ref{fig:transport_glasma_b}, as a function of $\delta\tau=\tau-\tau_\mathrm{form}$. Early calculations
used a Fokker-Planck equation with analytical fields~\cite{Carrington:2020sww,Carrington:2022bnv}, followed by
Wong's equations in numerical fields, first in comparison with Langevin
dynamics~\cite{Liu:2020cpj,Khowal:2021zoo}, and then to extract $\kappa$ at finite mass and
momentum~\cite{Avramescu:2023qvv}. As for jets, $\kappa$ peaks at early times, near $\kappa_\mathrm{glasma}
\approx 20\,\mathrm{GeV^2/fm}$ when summed over components, and is larger along the beam direction,
$\kappa_L>\kappa_T$. The momentum broadening is not linear in time~\cite{Liu:2020cpj,Khowal:2021zoo}, unlike
in Langevin dynamics~\cite{Moore:2004tg}, since the kicks from the fields are coherent and not random. Both
$\hat{q}$ and $\kappa$ are thus large in the glasma, across multiple methods, and the question is whether
their effect survives when propagated to observables.

\begin{figure}[t]
  \centering
  \hspace*{\fill}\subcaptionbox{$D$-meson observables\label{fig:hq_observables_a}}{\raisebox{0.0175\textwidth}{\shortstack{\includegraphics[height=0.191\textwidth]{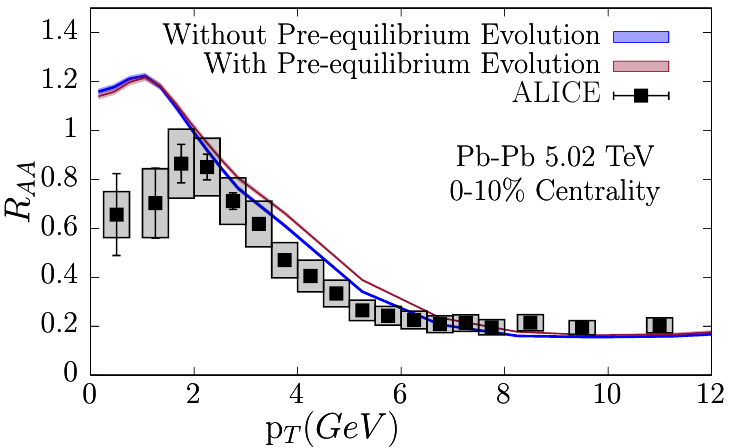}\\[-2pt]\includegraphics[height=0.191\textwidth]{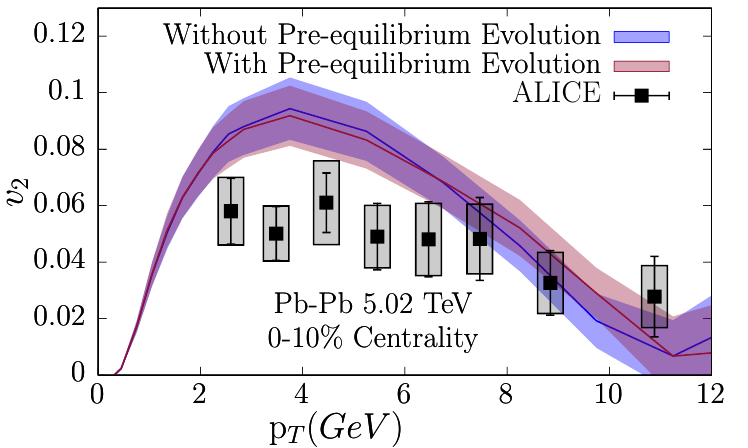}}}}\hspace{\fill}
  \subcaptionbox{Azimuthal correlations\label{fig:hq_observables_b}}{%
    \setlength{\dphiunit}{\dimexpr\textwidth/4425\relax}%
    \begin{tikzpicture}[x=\dphiunit, y=\dphiunit, font=\fontsize{8}{9.6}\selectfont, inner sep=0pt, outer sep=0pt]
      \useasboundingbox (-265,-215) rectangle (1490,1512);
      \begin{scope}
        \clip (-8,-8) rectangle (1456,1508);
        \node[anchor=south west] at (-392,-341) {\includegraphics[width=1932\dphiunit]{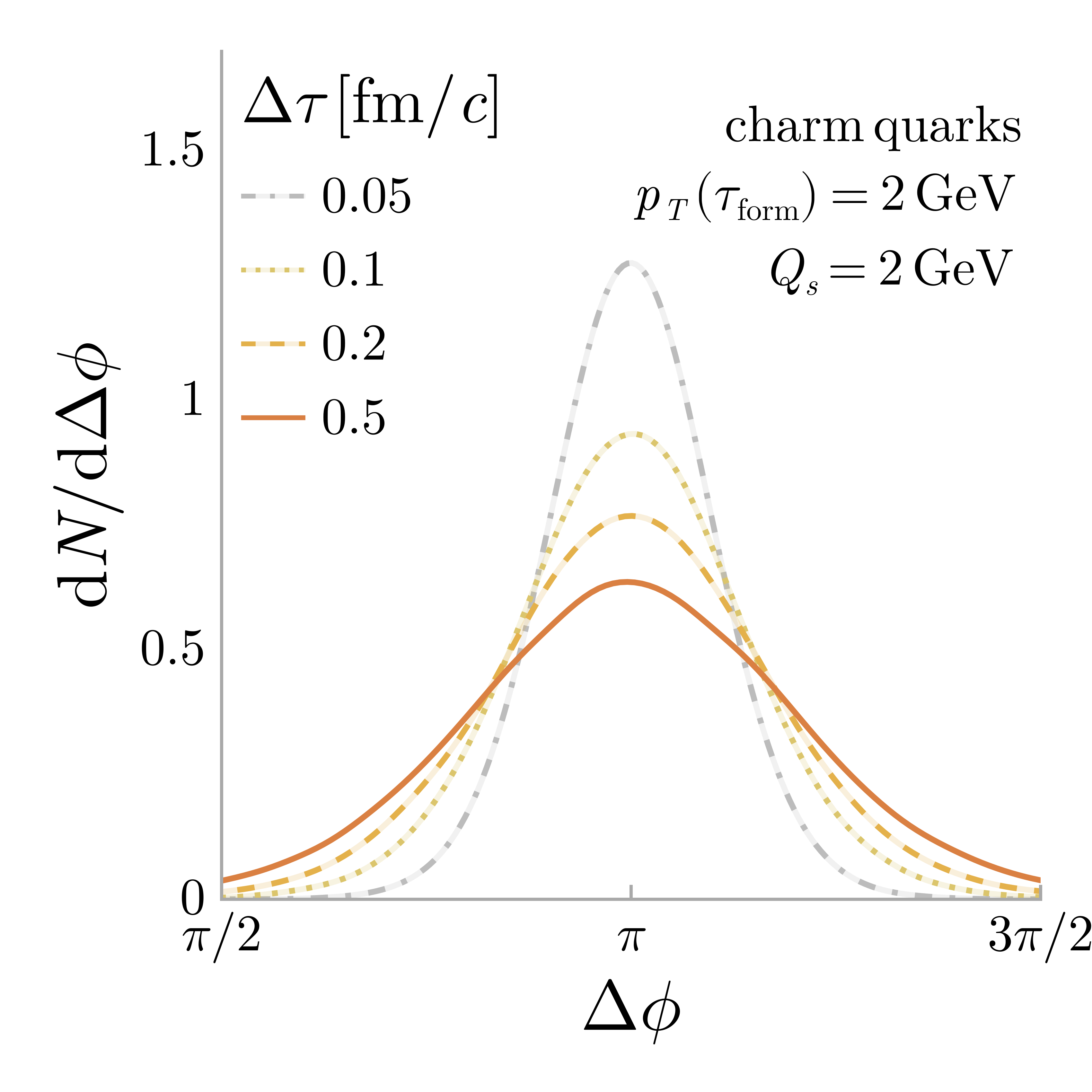}};
        \fill[white] (33,1330) rectangle (505,1475);
        \fill[white] (165,800) rectangle (355,1290);
        \fill[white] (715,1190) rectangle (1449,1425);
        \fill[white] (955,1055) rectangle (1449,1195);
      \end{scope}
      \node[anchor=west] at (36,1400) {$\delta\tau\,[\mathrm{fm}/c]$};
      \foreach \l/\v in {1244/0.05, 1113/0.1, 983/0.2, 852/0.5} \node[anchor=west] at (172,\l) {$\v$};
      \node[anchor=east] at (1440,1400) {charm quarks};
      \node[anchor=east] at (1440,1290) {$p_T(\tau_\mathrm{form})=2\,\mathrm{GeV}$};
      \node[anchor=east] at (1440,1180) {$Q_s=2\,\mathrm{GeV}$};
      \foreach \l/\v in {0/0, 443/0.5, 884/1, 1326/1.5} \node[anchor=east] at (-18,\l) {$\v$};
      \foreach \l/\v in {0/{\pi/2}, 725/{\pi}, 1451/{3\pi/2}} \node[anchor=base] at (\l,-88) {$\v$};
      \node[anchor=base, font=\fontsize{9.5}{11}\selectfont] at (725,-190) {$\Delta\phi$};
      \node[rotate=90, font=\fontsize{9.5}{11}\selectfont] at (-190,750) {$\mathrm{d}N/\mathrm{d}\Delta\phi$};
    \end{tikzpicture}}\hspace*{\fill}
  \caption{Effect of the early stages on the $D$-meson nuclear modification factor and elliptic flow, and on charm-pair azimuthal correlations.}
  \label{fig:hq_observables}
\end{figure}

\section{Phenomenology with hard probes in pre-equilibrium}

\paragraph{Heavy-quark observables in the glasma.}
The effect of the glasma is studied through \textit{nuclear modification factors}, \textit{elliptic flow} and
\textit{azimuthal correlations} of heavy flavor. In p-Pb collisions, the $D$-meson nuclear modification factor
$R_{pA}$ was obtained by evolving perturbatively produced charm quarks in the glasma, followed by
fragmentation. The glasma broadening alone, without any plasma stage, reproduces the
data~\cite{Ruggieri:2018rzi}. In Pb-Pb collisions, the Langevin drag and diffusion coefficients are fitted to
$R_{AA}$~\cite{Das:2015ana}, and the elliptic flow $v_2$ provides the actual test, since it is sensitive to
the early broadening~\cite{Das:2017dsh,Sun:2019fud}. When \textit{nuclear parton distribution functions}
(nPDFs)~\cite{Eskola:2021nhw} are also included in $R_{AA}$, they dominate the suppression, while the glasma
gives a modest additional contribution~\cite{Avramescu:2024poa}. Most recently, charm quarks were embedded in
a fully coupled evolution, with IP-Glasma, hydrodynamics and Langevin transport. Both $R_{AA}$ and $v_2$ then
show a weak sensitivity to the glasma stage, as shown in Fig.~\ref{fig:hq_observables_a}, from
Ref.~\cite{Singh:2025duj} and compared with ALICE data~\cite{ALICE:2021rxa,ALICE:2020iug}. The early
broadening is washed out by the subsequent evolution, although the early transport is so far treated as
diffusive.

A complementary observable is the correlation $\mathcal{C}(\Delta\phi)$ of charm-anticharm pairs in the
relative azimuthal angle $\Delta\phi$. The pairs are produced back to back, with a sharp peak at
$\Delta\phi=\pi$, which broadens as they evolve in the glasma for a time $\delta\tau = \tau -
\tau_\mathrm{form}$, as shown in Fig.~\ref{fig:hq_observables_b}, from
Refs.~\cite{Avramescu:2024poa,Avramescu:2024xts}. The width from the glasma alone, $\sigma_{\Delta\phi}
\approx 0.3$ at $\delta\tau = 0.3\,\mathrm{fm}/c$, is comparable to the full QGP
effect~\cite{Nahrgang:2013saa,Cao:2015cba,Zhao:2024oma}. The color charges $Q^a$ and $\bar{Q}^a$ of the pair
also decorrelate, and the pair may melt~\cite{Oliva:2024rex,Pooja:2024rnn} with probability
$\mathcal{P}_\mathrm{melting} = 1 - \exp[-\zeta\,(\mathcal{G}-1)^2]$, where $\mathcal{G}=-Q^a\bar{Q}^a/q_2$ is
the color correlator normalized by the quadratic Casimir invariant $q_2$, and $\zeta$ is a parameter. Charm
production was also proposed as a signature of pre-equilibrium~\cite{Coquet:2026vfh}. The glasma thus has a
potentially large effect on certain heavy-flavor observables in isolation, but all the stages must be combined
consistently to establish which of these effects survive.

\begin{figure}[t]
  \centering
  \includegraphics[trim=16 14 13 26, clip, width=0.74\textwidth]{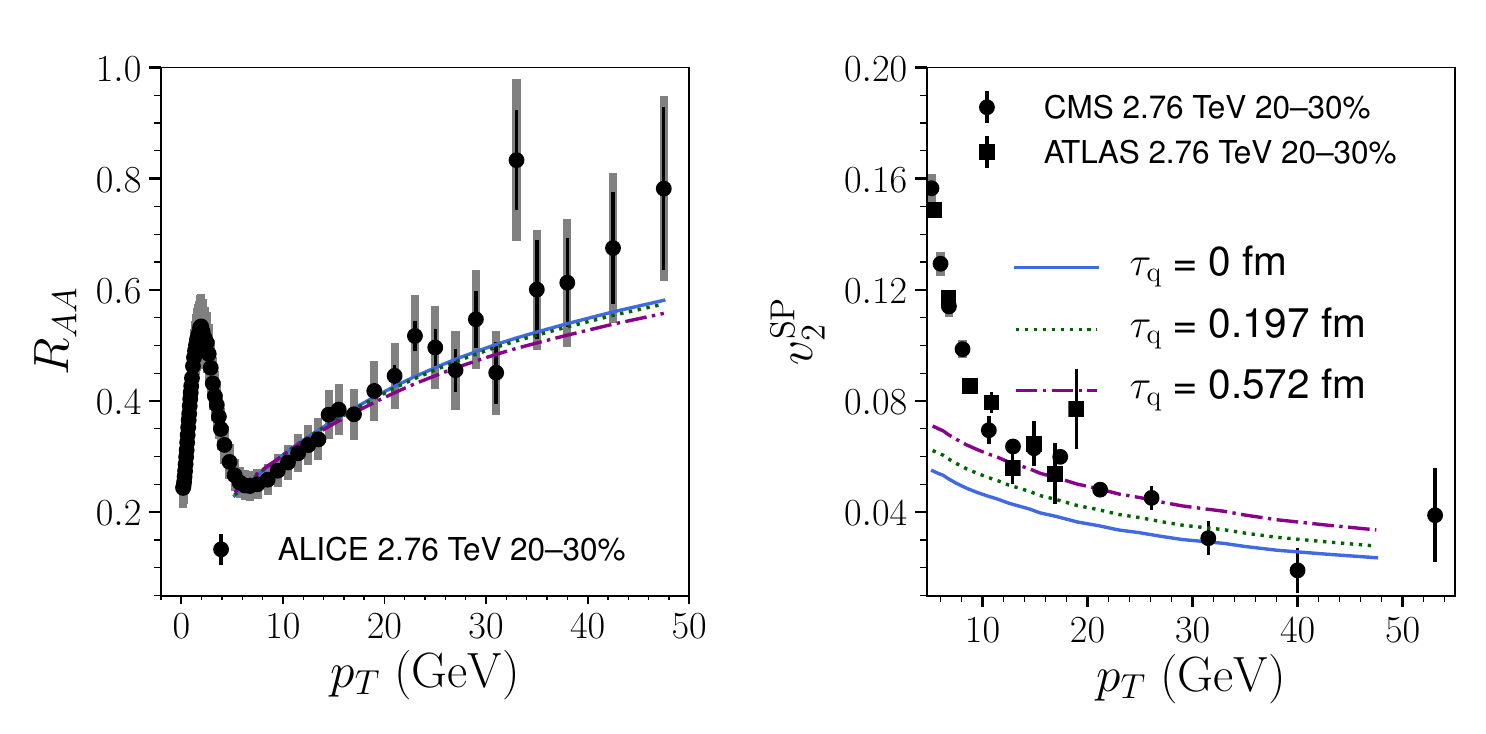}
  \caption{Nuclear modification factor \textit{(left)} and elliptic flow \textit{(right)} for different quenching onset times.}
  \label{fig:jets_prehydro}
\end{figure}

\paragraph{Jets in pre-hydrodynamic evolution.}
For jets, the sensitivity to the early stages is studied by varying the time $\tau_q$ at which quenching
starts. In an early approach~\cite{Andres:2019eus}, the EKRT initial state~\cite{Eskola:1999fc} was coupled to
hydrodynamics and jet quenching, with $\hat{q} = 2K\varepsilon^{3/4}$~\cite{Andres:2016iys}, where
$\varepsilon$ is the energy density and $K$ is fitted to $R_{AA}$ for each $\tau_q$. Once $R_{AA}$ is fixed in
this way, $v_2$ is sensitive to the onset of quenching, as shown in Fig.~\ref{fig:jets_prehydro} for Pb-Pb
collisions, from Ref.~\cite{Andres:2019eus}. The data prefer a late onset, $\tau_q \approx
0.6\,\mathrm{fm}/c$, with no quenching in the preceding non-equilibrium stage. Other energy loss models also
require delayed quenching~\cite{Noronha-Hostler:2016eow}. A recent Bayesian analysis of the jet $R_{AA}$ and
$v_2$, based on IP-Glasma, hydrodynamics and jet quenching with color coherence, prefers an earlier onset,
$\tau_q \approx 0.24\,\mathrm{fm}/c$, again driven by $v_2$~\cite{Pablos:2025cli}. Related studies address the
initial stages~\cite{Zigic:2019sth,Stojku:2020wkh,Adhya:2024nwx} and the radiation with vacuum propagation
before hydrodynamics~\cite{Andres:2022bql}.

The data thus suggest little quenching in the pre-hydrodynamic phase, which can be explained as a path-length
effect. However, these extrapolations to early times include neither the glasma nor the anisotropy of the
hydrodynamic stage. Beyond $R_{AA}$ and $v_2$, the time structure of the medium may be probed with top
quarks~\cite{Apolinario:2017sob}, time reclustering of jets~\cite{Apolinario:2020uvt} and energy
correlators~\cite{Barata:2025zku}. The initial jet virtuality may also have an effect, set by the ratio of the
medium and jet formation times~\cite{Lamas:2026ntq}.

\pagebreak
\compactspaces
\section{Medium-induced radiation in the glasma}

\begin{figure}[!h]
  \centering
  \hspace*{\fill}\subcaptionbox{Momentum broadening in the glasma\label{fig:new_results_a}}{\includegraphics[trim=7.0 6.4 6.4 7.2, clip, height=0.3200\textwidth]{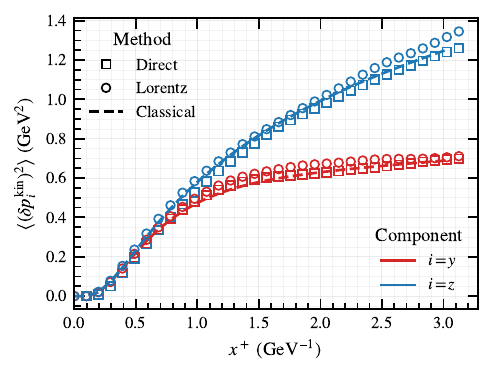}}\hspace{\fill}
  \subcaptionbox{Gluon emission rate in color domains\label{fig:new_results_b}}{\includegraphics[trim=6.5 12.4 9.5 6.9, clip, height=0.3201\textwidth]{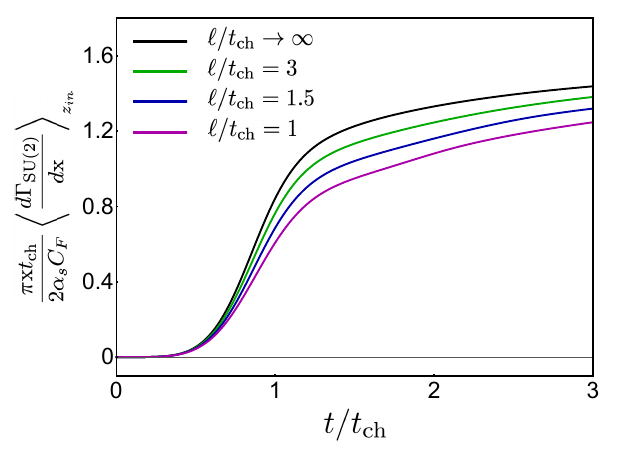}}\hspace*{\fill}
  \caption{Momentum broadening and medium-induced radiation of jets in the glasma.}
  \label{fig:new_results}
\end{figure}

Momentum broadening is accompanied by in-medium gluon radiation, which is not yet fully taken into account in
the glasma. In the QGP, this radiation is described by several approaches, such as
BDMPS-Z~\cite{Baier:1996kr,Zakharov:1997uu}, recently solved numerically without its usual
approximations~\cite{Leitao:2026fgh}, GLV~\cite{Gyulassy:2000er} and AMY~\cite{Arnold:2002ja}. They rely on
independent scatterings, with medium fields correlated locally in time, $\langle
A(t,\boldsymbol{x}_\perp)\,A(t',\boldsymbol{y}_\perp)\rangle \propto
\delta(t-t')\,\gamma(\boldsymbol{x}_\perp-\boldsymbol{y}_\perp)$, where $\boldsymbol{x}_\perp$ and
$\boldsymbol{y}_\perp$ are now transverse to the jet and $\gamma$ is determined by the scattering potential
$V$. This does not hold in the glasma, where the fields are correlated over an intrinsic length $1/Q_s$.

\paragraph{Quantum jets in the glasma.}
Radiation in realistic glasma fields requires the quantum evolution of the jet~\cite{Avramescu:2026qro}. The
quark state $|\psi; x^+\rangle$, truncated to the $|q\rangle$ Fock sector, evolves according to
\begin{equation}
  \mathrm{i}\,\frac{\partial}{\partial x^+}\,|\psi; x^+\rangle = \frac{1}{2}\,P^-(x^+)\,|\psi; x^+\rangle ,
  \label{eq:schrodinger}
\end{equation}
where $P^-$ is the light-front QCD Hamiltonian~\cite{Li:2020uhl,Li:2021zaw,Li:2023jeh,Li:2025wzq} and $x^\pm =
t \pm x$ are now defined along the jet. In the glasma fields, the gauge-invariant kinetic momentum
$p_i^\mathrm{kin} = p_i - g A_i$ differs from the canonical momentum $p_i$~\cite{Avramescu:2026fgv}. As in
Eq.~\eqref{eq:force}, the kinetic broadening follows from a force correlator,
\begin{equation}
  \langle(\delta p_i^\mathrm{kin})^2\rangle = \frac{g^2}{4}\int_0^{x^+}\!\mathrm{d}s^+\int_0^{x^+}\!\mathrm{d}\bar{s}^+\,
  \langle\psi;0|\,\hat{\mathcal{F}}_i(s^+)\,\hat{\mathcal{F}}_i(\bar{s}^+)\,|\psi;0\rangle ,
  \label{eq:quantum}
\end{equation}
where $\hat{\mathcal{F}}_i$ is now the Lorentz force operator. The direct evaluation and the force correlator
agree with the classical result, as shown in Fig.~\ref{fig:new_results_a}, from Ref.~\cite{Avramescu:2026qro}.
The next step is to extend the Fock expansion to the $|qg\rangle$ sector and study gluon radiation.

\paragraph{Gluon emission in color domains.}
The finite correlation length of the glasma can be included in a simplified model, where the jet successively
crosses independent color domains of size $\ell\sim 1/Q_s$~\cite{Barata:2024xwy}. Each domain $n$ represents a
flux tube, with a static and homogeneous SU(2) color-electric field $\boldsymbol{E}^a_n$ along the beam axis,
given by the potential $A^{0,a} = \boldsymbol{x}_\perp\cdot\boldsymbol{E}^a_n$. In these fields, a soft gluon
of energy $\omega$ is emitted with the rate
\begin{equation}
  \omega\,\frac{\mathrm{d}\Gamma}{\mathrm{d}\omega} = \frac{2\alpha_s C_F}{\omega^2}\,\mathrm{Re}\!\int_0^t\!\mathrm{d}s\,
  \boldsymbol{\nabla}_{\boldsymbol{x}_\perp}\!\cdot\boldsymbol{\nabla}_{\boldsymbol{y}_\perp}\langle \mathcal{K}(\boldsymbol{x}_\perp,t;\boldsymbol{y}_\perp,s)-\mathcal{K}_0(\boldsymbol{x}_\perp,t;\boldsymbol{y}_\perp,s)\rangle\big|_{\boldsymbol{x}_\perp=\boldsymbol{y}_\perp=0} ,
  \label{eq:rate}
\end{equation}
where $\alpha_s = g^2/(4\pi)$, $C_F$ is the quark color factor, $\mathcal{K}$ and $\mathcal{K}_0$ are the
emission kernels from time $s$ to $t$ in the fields and in vacuum, and the average is over
Gaussian-distributed fields $\boldsymbol{E}^a_n$. A single domain gives synchrotron-like
radiation~\cite{Aurenche:2012qk}, while emissions from different domains interfere destructively. The rate
thus decreases for smaller domains, or larger $Q_s$, as shown in Fig.~\ref{fig:new_results_b}, from
Ref.~\cite{Barata:2024xwy}, where $t_\mathrm{ch}$ is the characteristic formation time, $\mathrm{x}$ the gluon
energy fraction and $z_\mathrm{in}$ the initial jet position. The expansion of the glasma is not yet included.
The anisotropy of the medium may also polarize the jets~\cite{Hauksson:2023tze}.

\paragraph{Energy loss in small systems.}
The impact of the short-lived glasma may be estimated from the BDMPS-Z energy loss, $\Delta E \sim
\alpha_s\,\hat{q}\,L^2$, in a medium of length $L$~\cite{Baier:1996kr,Zakharov:1997uu}. This does not
necessarily apply to the glasma fields, but provides an order-of-magnitude estimate of the effect. With
$\hat{q}_\mathrm{glasma}$ averaged over $\tau\lesssim 1/Q_s$ and $\hat{q}_\mathrm{QGP}$ at the temperature
$T\approx 0.2\,\mathrm{GeV}$, the energy loss in the glasma is about $1\%$ of that in the QGP in Pb-Pb
collisions, but about $13\%$ in the smaller O-O system~\cite{Avramescu:2026qro}. Pre-equilibrium effects are
thus expected to be more important in small systems, where recent O-O measurements indicate parton energy
loss~\cite{CMS:2025bta,ALICE:2026zck,ATLAS:2026fos}.

\begin{figure}[t]
  \centering
  \hspace*{\fill}\subcaptionbox{Transport coefficient of jets\label{fig:ekt_a}}{\includegraphics[trim=10.0 10.4 11.8 10.6, clip, height=0.3200\textwidth]{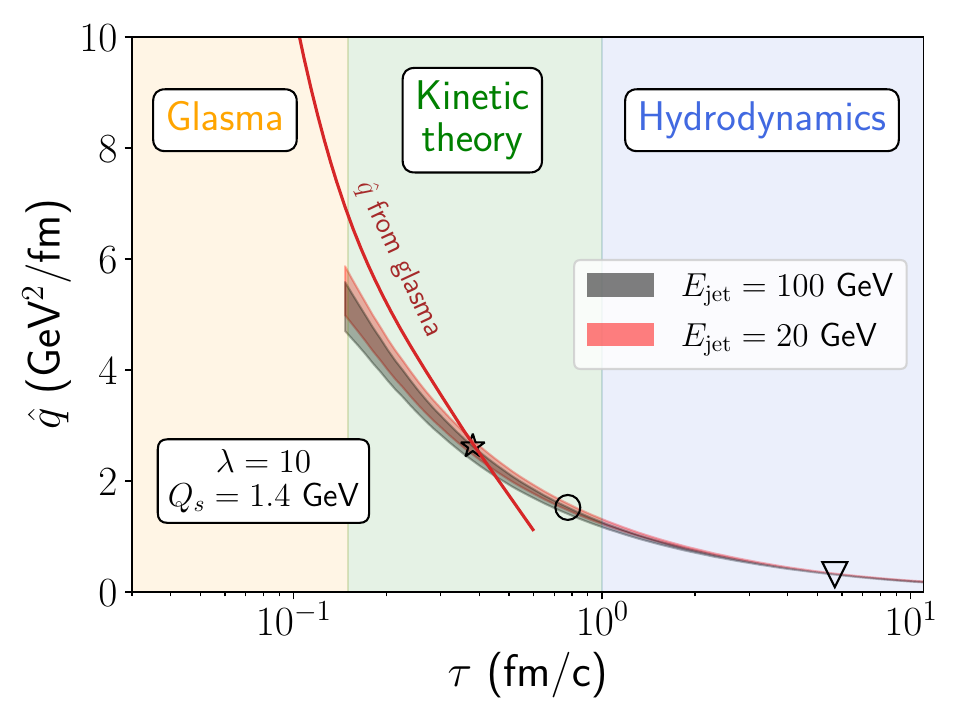}}\hspace{\fill}
  \subcaptionbox{Medium-induced gluon spectrum\label{fig:ekt_b}}{\includegraphics[trim=10.0 7.8 9.8 29.0, clip, height=0.3146\textwidth]{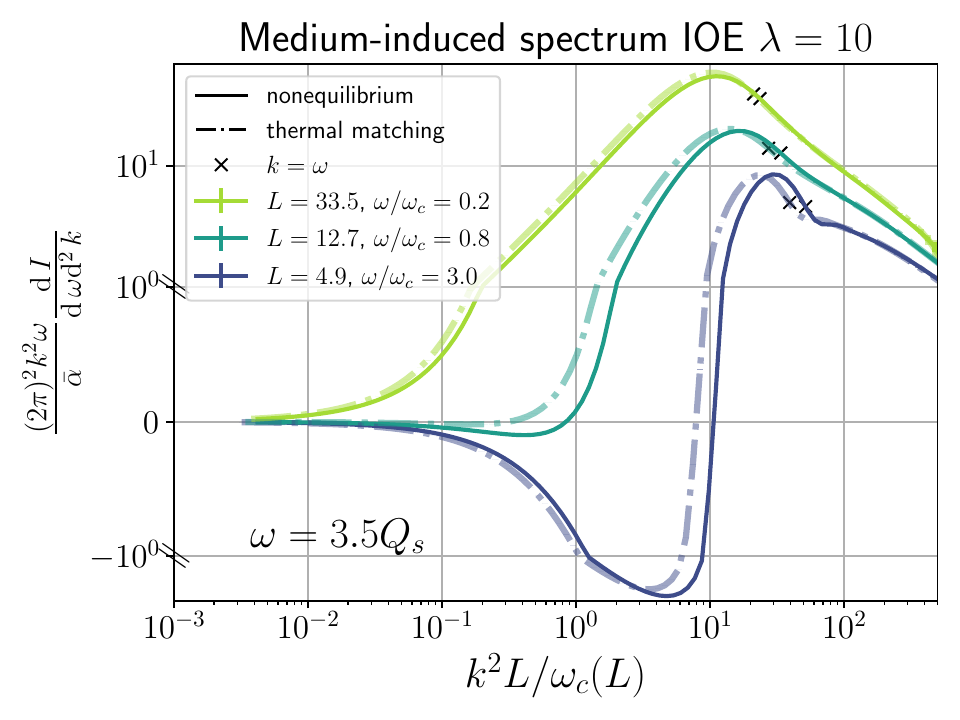}}\hspace*{\fill}
  \caption{Transport coefficient and medium-induced radiation of jets in EKT.}
  \label{fig:ekt}
\end{figure}

\section{Effective Kinetic Theory}
The glasma is connected to the QGP through \textit{bottom-up
thermalization}~\cite{Baier:2000sb,Berges:2013fga,Kurkela:2015qoa,Schlichting:2019abc,Berges:2020fwq}. The
gluon momentum distribution is initially highly anisotropic, until QCD processes produce soft particles that
thermalize the medium, which becomes isotropic on the time scale
$\tau_\mathrm{BMSS}=\alpha_s^{-13/5}\,Q_s^{-1}$. Related studies address isotropization from CGC
fields~\cite{Epelbaum:2013ekf} and quark production~\cite{Cabodevila:2023htm,BarreraCabodevila:2025vir}.

\paragraph{Transport coefficients in EKT.}
In EKT, the probe receives momentum kicks from scatterings off quarks and gluons, whose distributions obey
\begin{equation}
  -\frac{\partial}{\partial\tau} f_{q,g} =
  \big(\mathcal{C}_{1\leftrightarrow 2} + \mathcal{C}_{2\leftrightarrow 2} + \mathcal{C}_{\tau}\big)[f_{q,g}] ,
  \label{eq:boltzmann}
\end{equation}
where $\mathcal{C}_{1\leftrightarrow 2}$, $\mathcal{C}_{2\leftrightarrow 2}$ and $\mathcal{C}_\tau$ account
for inelastic collisions, elastic collisions and the longitudinal expansion, starting from overoccupied
gluons, $f_g\sim 1/\alpha_s$, at $Q_s\tau\sim 1$. The transport coefficients follow from the \textit{Hard
Thermal Loop} (HTL) scattering matrix element $\mathcal{M}$, integrated over the phase space of the
medium~\cite{Boguslavski:2023fdm,Boguslavski:2024ezg,Boguslavski:2024jwr},
\begin{equation}
  \hat{q},\ \kappa \propto \int \mathrm{d}\Gamma_\mathrm{PS}\; \boldsymbol{q}^2 \,|\mathcal{M}|^2\, f_{q,g}(\boldsymbol{k})\,[1\pm f_{q,g}(\boldsymbol{k}')] ,
  \label{eq:ektcoeff}
\end{equation}
where $\mathrm{d}\Gamma_\mathrm{PS}$ is the phase-space measure, $\boldsymbol{k}$ and $\boldsymbol{k}'$ are
the momenta of the medium particle before and after the scattering, $\boldsymbol{q}$ is the momentum transfer,
perpendicular to the jet for $\hat{q}$, and the signs $+$ and $-$ are for gluons and quarks. The relevant
scales are the Debye mass $m_D$ for soft momenta and $Q_s$ for hard momenta. While the glasma fields deflect
the probe coherently, in EKT it scatters incoherently off particles, and the question is whether the two
descriptions connect smoothly.

\paragraph{Jets and heavy quarks in EKT.}
The two descriptions are compared by matching the energy density in EKT to the glasma at $Q_s\tau \sim 1$. For
jets, $\hat{q}$ depends on a cutoff on the transverse momentum transfer, fixed by matching to
JETSCAPE~\cite{JETSCAPE:2021ehl} at a given jet energy. The glasma then connects smoothly onto EKT,
$\hat{q}_\mathrm{glasma}\approx\hat{q}_\mathrm{EKT}$, as shown in Fig.~\ref{fig:ekt_a} for $\lambda=g^2N_c$
with $N_c$ colors, from Refs.~\cite{Boguslavski:2024ezg,Boguslavski:2024jwr}, with related calculations in
Refs.~\cite{Boguslavski:2023jvg,Danhoni:2026gve,Danhoni:2026wjl}. For heavy quarks, the same matching fails,
since the glasma overshoots EKT, $\kappa_\mathrm{glasma}\neq\kappa_\mathrm{EKT}$~\cite{Boguslavski:2023fdm},
while other studies of $\kappa$ are given in Refs.~\cite{Du:2023izb,Pandey:2023dzz,Backfried:2024rub}. The
agreement could improve with a better matching and by including anisotropic screening and plasma
instabilities~\cite{Dumitru:2005gp}, which also affect
broadening~\cite{Dumitru:2007rp,Carrington:2016mhd,Hauksson:2021okc}. In the hydrodynamic stage, heavy quarks
also couple to the phonons of the QGP fluid~\cite{Kirchner:2025xdb}.

\paragraph{Radiation in EKT.}
Gluon radiation was also computed in kinetic theory~\cite{Barata:2025agq}. The bare jet quenching parameter
$\hat{q}_0$ and the screening mass $\mu_*$ extracted from EKT define the scattering potential
$V(\boldsymbol{r}_\perp,t) \simeq [\hat{q}_0(t)/4]\,\boldsymbol{r}_\perp^2
\log[1/(\boldsymbol{r}_\perp^2\mu_*^2(t))]$ at transverse distance $\boldsymbol{r}_\perp$ and time $t$, which
enters the energy loss in the improved opacity expansion~\cite{Barata:2020sav}. Compared with a thermal system
of the same energy density, the non-equilibrium stage modifies the gluon spectrum, more strongly for shorter
media, as shown in Fig.~\ref{fig:ekt_b}, from Ref.~\cite{Barata:2025agq}, for gluons of energy $\omega$ and
transverse momentum $k$ in a medium of length $L$, with the characteristic energy $\omega_c$. Related studies
address radiation in anisotropic plasmas~\cite{Altenburger:2025iqa} and the thermalization and quenching of
jets and minijets~\cite{Mehtar-Tani:2022zwf,Zhou:2024ysb}.

\section{Summary}
In the glasma, $\hat{q}$ and $\kappa$ are anisotropic and up to an order of magnitude above their equilibrium
values, consistently across methods. The early broadening affects the heavy-quark $v_2$, $R_{AA}$ and
back-to-back correlations. For jets, current data do not require energy loss in the pre-hydrodynamic phase,
but the glasma contribution may become significant in small systems. A first priority is therefore to describe
jet quenching in the glasma, by computing the medium-induced radiation in realistic glasma fields. Another
important avenue is a consistent coupling between the glasma and EKT for hard probes. Ultimately, all the
stages must be combined to quantify the effect of pre-equilibrium on observables, and thus establish whether
hard probes are sensitive to the early stages.

\section*{Acknowledgments}

This work was funded by the Research Council of Finland, the Centre of Excellence in Quark Matter (projects
346324 and 364191), and by the Vilho, Yrj\"o and Kalle V\"ais\"al\"a Foundation. I am supported by the
European Union (ERC, QGPthroughEECs, grant agreement No. 101164102). Views and opinions expressed are however
those of the author only and do not necessarily reflect those of the European Union or the European Research
Council. Neither the European Union nor the granting authority can be held responsible for them.

\end{document}